%% file: cf_recording-extended.tex
\documentclass[runningheads]{llncs}

\usepackage[T1]{fontenc}
\usepackage{amsmath}

\DeclareRobustCommand{\svdots}{
  \vbox{%
    \baselineskip=0.33333\normalbaselineskip
    \lineskiplimit=0pt
    \hbox{.}\hbox{.}\hbox{.}%
    \kern-0.2\baselineskip
  }%
}

\usepackage[utf8]{inputenc}
\usepackage[ampersand]{easylist}
\usepackage[inline, shortlabels]{enumitem}
\usepackage{graphicx}
\usepackage{listings}
\usepackage{keyjavadl}

\usepackage{csquotes}
\usepackage{microtype}
\DisableLigatures{encoding = T1, family = tt* }
\usepackage{caption}
\usepackage{subcaption}
\usepackage{booktabs}
\usepackage{marvosym}
\usepackage{graphicx}
\usepackage{amsmath}

\usepackage{amsthm,amssymb,mathtools}
\usepackage{graphics}
\usepackage{listings,chngcntr}
\usepackage[dvipsnames]{xcolor}
\usepackage{xspace}
\usepackage{tikz}
\usepackage{utfsym}
\usepackage{hyperref}
\usepackage{color}

\usepackage{wrapfig}
\usepackage{float}
\usepackage{subcaption}

\let\origthelstnumber\thelstnumber
\makeatletter
\newcommand*\Suppresslinenumber{%
  \lst@AddToHook{OnNewLine}{%
    \let\thelstnumber\relax%
     \advance\c@lstnumber-\@ne\relax%
    }%
}

\newcommand*\Reactivatelinenumber{%
  \lst@AddToHook{OnNewLine}{%
   \let\thelstnumber\origthelstnumber%
   \advance\c@lstnumber\@ne\relax}%
}

\makeatother

\usepackage{tikz}
\usetikzlibrary{tikzmark,decorations.pathmorphing,positioning}

\newcounter{listingsCounter}

\def\trace{control flow trace\xspace}

\def\traces{control flow traces\xspace}

\title{Control Flow Trace Recording for\\ Debugging, Testing, and Partial Verification\\(extended version)}
\titlerunning{Control Flow Trace Recording}

\author{Lukas Gr\"atz\orcidID{0000-0002-9716-3142} \and Reiner H\"ahnle\orcidID{0000-0001-8000-7613}}
\institute{Technical University of Darmstadt, Darmstadt, Germany\\
\email{$\{$lukas.graetz,reiner.haehnle$\}$@tu-darmstadt.de}}

\begin{document}
\AtBeginEnvironment{lstlisting}{\refstepcounter{listingsCounter}}
\renewcommand{\thelstlisting}{\arabic{listingsCounter}}

\maketitle              

\begin{abstract}
  \input{recording_abstract.tex}
\end{abstract}

\input{content-extended.tex}

\subsection*{Acknowledgments}
This work was supported by National Research Center for Applied
Cyber­security Athene Project ``ABC---Control-Flow Fingerprinting for
Malware''.

%
%
%
\bibliographystyle{splncs04}
\bibliography{cocos.bib}

\end{document}

%% file: recording_abstract.tex
Control flow trace recording is a technique for recording the control
flow of a program run without storing memory states. It is more
efficient than memory trace recording and does not suffer from privacy
issues due to leaked input data. Accordingly, it is used in the
software industry to produce automatic
bug reports. However, the current state of art produces machine-level
and platform dependent traces. Our first contribution is an approach
to record source-level control flow traces on the user's side.  In our
evaluation, trace recording has a modest run time overhead and a
negligible memory overhead which makes it usable in interactive
scenarios.  Our second contribution is the exploration of symbolic
execution guided by the recorded traces for novel kinds of analyses
between debugging, testing, and verification.


%% file: content-extended.tex
\begin{flushright}
  \emph{This paper is dedicated to David Basin\\ on the occasion of his 65th birthday.}
\end{flushright}

\section{Introduction and Motivation}\label{sec:intro}

A \emph{\trace} is a recording of the control flow a program takes
during execution, containing information of the exact control flow
path. For a compact trace format and optimized trace recording, one
only stores control flow \emph{decisions} in the trace; memory content
and input values are \emph{not} included. Most decisions only need one
bit, for instance, whether an \lstinline|if| body is entered or not. A
few explicit source code positions are needed, while memory addresses
are redundant. Trace recording can be realized by \emph{source code
  instrumentation}; in all our setups, a standard compiler or runtime
is sufficient.  We provide instrumentation for C,
{C\nolinebreak[4]\raisebox{.2ex}{\texttt{++}}}, and \textsc{Java}, but
the principle is applicable to any programming language.

\begin{figure}[tb]
\centering
  \caption{\label{fig:workflow}Basic workflow of control flow recording and retracing}
\includegraphics[width=.8\linewidth]{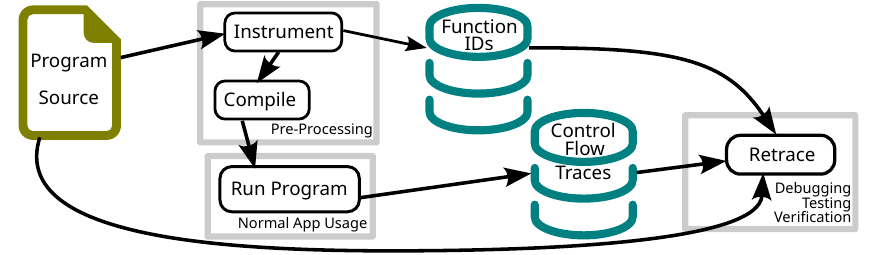}
\end{figure}

Given a trace, we can reconstruct the execution path recorded in
it. We call this \emph{retracing}.  The workflow is divided into three
steps, \emph{pre-processing}, \emph{program execution}, and
\emph{retracing}, see Fig.~\ref{fig:workflow}. Each step is executable
on a dedicated machine to minimize interference with productive usage
of the application under analysis.  Instead of constantly storing the
trace to disk, we can also take the snapshot of an in-memory
\emph{ring buffer} trace (as done in \cite{REPT} for bug reporting).

\begin{figure}[tb]
\captionsetup{name={Listing}}
\caption{Example program (insertion sort); \emph{left:} original, \emph{right:} instrumented} \label{lst:example}
\begin{tabular}{l|l}
~ \qquad
\begin{lstlisting}[basicstyle=\ttfamily\scriptsize,numbers=left,xleftmargin=2em,numbersep=5pt,columns=flexible]
void sort(int a[], int len) {
   if (len <= 1) return;
   for (int k = 0; k < len; k++) {
      int i; int v = a[k];
      for (i$\,$=$\,$k; i$\,$>$\,$0 && v$\,$<$\,$a[i-1]; i--)
         a[i] = a[i-1];
      a[i] = v;
   }
}
\end{lstlisting}
 ~ &
\begin{lstlisting}[basicstyle=\ttfamily\scriptsize,language=C,columns=flexible]
void sort(int a[], int len) { _FUNC(0xa)
   if (len <= 1) {_IF return;} else {_ELSE}
   for (int k = 0; k < len; k++) { _LOOP
      int i; int v = a[k];
      for (i$\,$=$\,$k; i$\,$>$\,$0 && v$\,$<$\,$a[i-1]; i--)
         { _LOOP a[i] = a[i-1]; } _LOOP_END
      a[i] = v;
   } _LOOP_END
}
\end{lstlisting}
\end{tabular}
\end{figure}

We see three main usage scenarios for recording \traces:
\emph{Debugging} (interactive visualization), \emph{dynamic}
verification (testing), and \emph{static} verification (model
checking, deductive verification).  Recorded traces are already used
in bug reporting on selected hardware today \cite{REPT} and we believe
that \emph{platform-independent} tracing enables new applications. A
\trace fully captures the behavior of a program execution, yet is
completely independent of concrete memory contents during execution,
including concrete, possibly sensitive, input data. In fact, a \trace
represents not just one run of a program, but \emph{all runs} sharing
the same control flow path. For example, the same trace
is obtained by recording \lstinline|sort()| in
Listing~\ref{lst:example} for \emph{all} $2^{32}\!+\!1$ inputs
\lstinline|a,len| with \lstinline|len <= 1|.

By \emph{retracing}, we mean any kind of partial reconstruction of a
run of a program $P$ using a control flow trace $c$.
A powerful combination is obtained when combining \traces with
symbolic execution, which we call \emph{symbolic retracing}: with
symbolic retracing, we can find path constraints; by solving them, we
can get concrete input values and variables with the same control flow
behavior as the recorded execution.
In contrast to \emph{concolic execution} \cite{Godefroid12}, symbolic
retracing is driven by the trace, not by concrete input data.

\lstset{basicstyle=\ttfamily\footnotesize}
\begin{example}\label{ex:1}
  Instrumenting the code in Listing~\ref{lst:example} and executing
  \lstinline|sort([5,6],2)| yields the control flow trace
  \lstinline|Ca|\lstinline|OIOIOO|
  in the text format we introduce in Sect.~\ref{sec:record}.
  Symbolic retracing along that trace
  ends in a symbolic state with
  the path condition
  \lstinline|len|$\,$\lstinline|==|$\,$\lstinline|2|
  $\land$ \lstinline|a[0]|${\scriptscriptstyle\le}\,$\lstinline|a[1]|.
\end{example}
\lstset{basicstyle=\ttfamily\footnotesize}

The intermediate position of \traces between dynamic execution and
static analysis has interesting potential applications:

\begin{description}
\item[Privacy in Bug Reports.] Full program runs contain sensitive user
  input that should be obfuscated when deriving test cases.  A typical
  scenario are bug reports.
  Instead of concrete inputs (with sensitive data), one can augment a
  bug report with the \trace leading to the crash site.  See
  \cite{BetterBugReports} for a related project,
  where bug reports use fresh inputs generated on the same control flow
  using a constraint solver---we can avoid that overhead on the user's
  side by directly sending the trace without any inputs as but report.
  We discuss privacy in Section~\ref{sec:vis}.

\item[Timeless Debugging.]
  If one records at source level, one can interactively visualize the
  source code path in an IDE or debugger.  This makes it possible to
  jump into a called method, or select specific loop
  iterations. Existing debuggers and IDEs (like VisualStudio and
  IntelliJ) are based on breakpoints, which complicates navigation
  during debugging.
\item[Regression Testing.] After source code was modified, the control
  flow usually changes. However, many tests might not be affected:
  only those with code changes along their trace.  This can be checked
  syntactically.
\item[Instantiation of a Symbolic Trace.] Symbolic retracing of a program
  with a control flow trace yields a path condition that describes the
  set of all input vectors resulting in that path (see
  Ex.~\ref{ex:1}). We can use an SMT solver to find a concrete
  input vector and use it to synthesize a concrete test case. In
  Ex.~\ref{ex:1}, a new test instance would be
  \lstinline|a$_0$ = [0,1]| and \lstinline|len$_0$ = 2|. This has
  potential use in test minimization.
\item[Partial Verification.] In static software verification, we verify
  that program fulfills a formal specification, consisting of a pre-
  and a postcondition.  With symbolic retracing, we can perform
  automatic \emph{partial}, path-wise verification, because the path
  is finite.  In contrast, \emph{full} static verification typically
  involves an expert manually writing annotations in the form of
  invariants and method contracts.%
\item[Symbolic Testing.] Instead of concrete software execution, we can
  use symbolic inputs and symbolic retracing to check assertions.
  With Ex.~\ref{ex:1}, we might check
  \lstinline|assert len$\,$<$\,$2 $\lor$ a[0]$\,{\scriptstyle\le}\,\,$a[1]|.
  Normally, symbolic execution suffers from \emph{path explosion}
  \cite{baldoni2018survey}, but retracing follows a single control
  flow path.
\end{description}

The remaining paper is structured as follows: Sect.~\ref{sec:record}
discusses source-level trace recording, while Sect.~\ref{sec:eva}
presents the results of the experimental evaluation of trace
recording.  Sect.~\ref{sec:replay} contains the symbolic retrace
approach and applies it to \emph{debugging}, \emph{symbolic testing}
and \emph{partial verification}.
In Sect.~\ref{sec:review}, existing record and retrace techniques are
reviewed.  The conclusion is in Sect.~\ref{sec:conc}.

\section{Source-Level Control Flow Recording}\label{sec:record}

We show how to record control flow traces of a program execution. Our
traces encode the detailed control flow path the execution takes at
\emph{source code} level.  The following requirements are imposed:
First, executing the instrumented software in a productive setting
must be equally safe and secure than executing the unmodified
software. Second, the runtime overhead should be minimal. Third, the
size of the recorded traces should be optimized, because traces need
to be stored and sent to the developer, software owner, or community.

\subsection{Source Code Instrumentation}
\label{sec:inst}

\begin{table}[tb]
  \caption{Macros inserted by our instrumentation%
  }\label{tab:list}

  \lstset{basicstyle=\ttfamily\scriptsize}
  \begin{tabular}{@{}l@{~} | @{~}l@{~} | @{~}c@{~} | @{~} l@{}}
    Code Position & Instrumentation & Text Trace & Remarks \\ \hline%
    Begin \lstinline|if|/\lstinline|else|/loop body & \lstinline|_IF|/\lstinline|_ELSE|/\lstinline|_LOOP| & \lstinline|I|/\lstinline|O|/\lstinline|I| & \lstinline|else{_ELSE}| when \lstinline|else| missing \\
    After loop & \lstinline|_LOOP_END| & \lstinline|O| & \\
    Short-circuit \lstinline|&&|, \lstinline/||/, \lstinline|?:| & \lstinline|_COND(expr)| & $\in \{$\lstinline|O|, \lstinline|I|$\}$ & default: not instrumented %
    \\
    Case \lstinline|i| of a switch & \lstinline|_CASE(i,k)| & $\in \{$\lstinline|O|, \lstinline|I|$\}^\text{\lstinline|k|}$ & $\text{\lstinline|i|} \le \# \text{cases}< 2^\text{\lstinline|k|}$ \\
    \hline
    Begin of function $f$ &\lstinline|_FUNC($n_f$)| & \lstinline|C$n_f$| & \\
    End of function / return & \lstinline|_RETURN| & \lstinline|R| & default: not instrumented \\
    \hline
    Try block (C++/Java) & \lstinline|_TRY(idx)| & \lstinline|T| & saves variable \lstinline|idx| \\
    Catch block (C++/Java) & \lstinline|_CATCH(idx)| & \lstinline|J$n$| & \lstinline|$n$| value of \lstinline|idx| \\
    Call \lstinline|setjmp(e)| (C) & \lstinline|_SETJMP(e)| & $\in \{$\lstinline|T|, \lstinline|J$n$|$\}$ & \lstinline|$n$| value of \lstinline|idx| \\
    \hline
    Call \lstinline|fork()| (\textsc{posix}) & \lstinline|_FORK()| &$\in\{$\lstinline|F$i$O|, \lstinline|F$i$I|$\}$ & fork counter \lstinline|$i$|
    \\
    \hline
     Start tracing & \lstinline|_OPEN(trace_file)| & --- & default: when \lstinline|main()| starts
     \\
     Pause tracing & \lstinline|_PAUSE(ctx)| & --- & saves trace state to \lstinline|ctx| \\
     Resume tracing & \lstinline|_RESUME(ctx)| & --- & uses trace state \lstinline|ctx| \\
     End tracing & \lstinline|_CLOSE| & \lstinline|E| & default: before \lstinline|main()| returns
  \end{tabular}
  \lstset{basicstyle=\ttfamily\footnotesize}
\end{table}

Our implementation for C parses source code files using the libclang
parser and then inserts macros as instrumentation.  For an example
instrumentation in C, see the right of Listing~\ref{lst:example}.
The full list of instrumented macros for both C/C++ and Java is in
Table~\ref{tab:list}.  Transferring this to other programming
languages is straightforward; we only need to implement each macro
within that language, see below.

Instrumented macros are expanded in multiple steps. This permits
different trace formats and different tools for retracing (see
Sect.~\ref{sec:replay}). We developed a binary trace format, for fast
and compact bit-tracing (see Sect.~\ref{sec:bit-tracing}), as well as
the text trace format described below, for a human-readable
representation.

We record each function after it was called, because this
information is needed when retracing starts or when function calls are
resolved dynamically. Most control flow tracing approaches (see
discussion in Sect.~\ref{sec:review}) record a memory address for each
function. However, this is not an option here, because recent systems
have
\begin{enumerate*}[label=(\arabic*)]
\item address space layout randomization and
\item increased address lengths, as recent hardware architectures use
  as many as 64 bits per address.
\end{enumerate*}
Instead, for each function \lstinline|$f$|, our instrumentation
generates a small unique function ID \lstinline|$n_f$|, places the
instrumentation \lstinline|_FUNC($n_f$)| at the beginning of that
function and stores the mapping \lstinline|$\langle f, n_f \rangle$|
into a table of an SQLite 3 database. This allows a concurrent instrumentation
of multiple source files, needed for a robust integration into
the build pipeline of large software projects.

The letters \lstinline|I| and \lstinline|O| record the decision
between two options, see Table \ref{tab:list}.
In bit-tracing, \lstinline|I| is stored as bit \lstinline|1| and
\lstinline|O| as bit \lstinline|0|.
Hence, a bit~\lstinline|1| (letter~\lstinline|I|) may come from the
macros \lstinline|_COND(true)|, \lstinline|_IF| or \lstinline|_LOOP|
and a bit~\lstinline|0| (letter~\lstinline|O|) may come from
\lstinline|_COND(false)|, \lstinline|_ELSE| or
\lstinline|_LOOP_END|. Additionally, a switch case instrumentation
\lstinline|_CASE(i,k)| expands into a binary representation of
\lstinline|i| with \lstinline|k| bits.

With some macros, we record more information. In the text trace format,
we use uppercase letters and (in case of \lstinline|C|, \lstinline|J|
and \lstinline|F|) an optional number parameter, encoded as a lowercase
hexadecimal number without \lstinline|0x| prefix. For example,
\lstinline|_FUNC(0xa)| records trace element \lstinline|Ca|,
consisting of \lstinline|C| and \lstinline|0xa| $ = 10$.

The \lstinline|break|, \lstinline|continue| and \lstinline|goto|
commands are unconditional jumps to a fixed target, so there is no
branching to record. A \lstinline|return| jumps back to the location
from the function call inside the caller. Unlike in assembler, we
cannot manipulate the return location after the function call, so a
\lstinline|return| actually is an unconditional jump back:
The instrumentation \lstinline|_RETURN| to write the trace element
\lstinline|R| is optional.

An example control flow trace is \lstinline|CaOIOIOO| from
Ex.~\ref{ex:1}, recorded while executing the instrumented call of
\lstinline|sort([5,6],2)| from Listing~\ref{lst:example}. During
execution, the first macro \lstinline|_FUNC(0xa)| records
\lstinline|Ca|. The following \lstinline|O| comes from
\lstinline|_ELSE| in line 2, then we have an \lstinline|I| from
\lstinline|_LOOP| in line 3 and \lstinline|O| from
\lstinline|_LOOP_END| in line 6.  In the second iteration, the next
\lstinline|IO| comes again from \lstinline|_LOOP| in line 3 and loop
in line 6.  There is no third iteration, so the last \lstinline|O|
comes from \lstinline|_LOOP_END| in line 8.

The trace is only written while the trace file is open. To open the
 trace file, our instrumentation places the macro
 \lstinline|_OPEN(name)| at the beginning of the main function
 (compare Table \ref{tab:list}). To ensure that the trace is properly
 written, the macro \lstinline|_CLOSE| is placed on all return
 points of that function. \lstinline|_CLOSE| also records the
 letter \lstinline|'E'| as a trace end marker.  Abrupt program
 termination (if not due to a signal, see Sect.~\ref{sec:async}) is
 by explicitly calling a library function such as \lstinline|exit()|,
 \lstinline|_Exit()| or \lstinline|abort()|. Before such a function
 call, we also add the macro \lstinline|_CLOSE| to ensure the
 trace is written before the process terminates.

To trace exception handling, we count try-catch blocks in a global
variable \lstinline|try_count|.
For each try block, \lstinline|_TRY(idx)| increments
\lstinline|try_count|, copies it to a local variable \lstinline|idx|
and writes a \lstinline|T| to the trace. When an exception is caught,
\lstinline|_CATCH(idx)| reports the previously saved
\lstinline|idx|. Hence, we can reconstruct which try on the trace
corresponds to the catch.  Although C does not have try-catch, the C
standard defines non-local jumps with \lstinline|setjmp()| and
\lstinline|longjmp()| on a low level. Our instrumentation inserts a
macro \lstinline|_SETJUMP(e)| for each \lstinline|setjmp(e)| call,
which is internally modeled by the described try-catch approach.

\subsection{Trace Elements}\label{sec:traceelem}
As mentioned, the text trace is a sequence of \emph{trace elements}
consisting of an uppercase \textsc{ascii} letter \lstinline|C| plus an
optional (hexadecimal) number (compare Table~\ref{tab:list}).
We can convert a trace into an array with elements of type\smallskip

\indent\lstinline|struct trace_elem { char letter; int num }|.
\smallskip

\noindent
We also have a
script to convert binary traces into text traces.

\begin{table}[tb]
  \caption{Binary trace format}\label{tab:bittraceformat}
  \centering
  \lstset{basicstyle=\ttfamily\footnotesize}
  \begin{tabular}{@{} c @{~} | @{~} l @{~}| @{~} l @{}} %
    Text Trace & Byte & Remarks \\ \hline
    $\in\{$\lstinline|O|, \lstinline|I|$\}^{~}$
               &\lstinline|0b1111110x| & One bit \lstinline|x| $\in \{$\lstinline|0|, \lstinline|1|$\}$  \\
    $\in\{$\lstinline|O|, \lstinline|I|$\}^2$
               &\lstinline|0b111110xx|
                      & Two bits \lstinline|xx| $\in \{$\lstinline|0|, \lstinline|1|$\}^2$
    \\
    $\in\{$\lstinline|O|, \lstinline|I|$\}^3$
               &\lstinline|0b11110xxx|
                      & Three bits \lstinline|xxx| $\in \{$\lstinline|0|, \lstinline|1|$\}^3$ \\
    $\in\{$\lstinline|O|, \lstinline|I|$\}^4$
               &\lstinline|0b1110xxxx|
                      & Four bits \lstinline|xxxx| $\in \{$\lstinline|0|, \lstinline|1|$\}^4$ \\
    $\in\{$\lstinline|O|, \lstinline|I|$\}^5$
               &\lstinline|0b110xxxxx| & Five bits \lstinline|xxxxx|  $\in \{$\lstinline|0|, \lstinline|1|$\}^5$ \\
    $\in\{$\lstinline|O|, \lstinline|I|$\}^6$
               &\lstinline|0b10xxxxxx| & Six bits \lstinline|xxxxxx|  $\in \{$\lstinline|0|, \lstinline|1|$\}^6$ \\
        \hline
               &\lstinline|0b0000xxxx| & 4 bit function ID \lstinline|0bxxxx| \\
               &\lstinline|0b0001xxxx| & 12 bit function ID (1 extra byte) \\
    \lstinline|C$n$|
               &\lstinline|0b0010xxxx| & 20 bit function ID (2 extra bytes) \\
               &\lstinline|0b0011xxxx| & 28 bit function ID (3 extra bytes) \\
               &\lstinline|0b01000110| & 32 bit function ID $n$ (4 extra bytes) \\
    \hline
    $\in \{$\lstinline|A|$,\dotsc,$\lstinline|Z|$\}$
               &\lstinline|0b010xxxxx|
                      &Upper case \textsc{ascii} letter in \textsc{ascii} encoding \\
    \hline
    $\in\{$\lstinline|J$n$|, \lstinline|F$n$|$\}$
        &\lstinline|0b011xxxxx|
        & Encodes letter \lstinline|J| or \lstinline|F| and \lstinline|$n$| in extra bytes
  \end{tabular}
  \lstset{basicstyle=\ttfamily\footnotesize}
  \vspace{-.3cm}
\end{table}

\subsection{Bit Trace Recording}
\label{sec:bit-tracing}

The binary trace format, given in Table \ref{tab:bittraceformat}, is
designed to save space compared to the text trace format:
First, the one-byte text elements \lstinline|O| and \lstinline|I| are
stored as bits in groups of up to six bits in a byte. Second, numbers
do not need to be encoded as hexadecimal, so we need only half of the
bytes for each number, rounded up.

In contrast to text trace recording, more computation is needed to do
bit manipulation: it takes fewer assembler instructions to copy bytes
\lstinline|O| or \lstinline|I| to the trace buffer. On the other hand,
we optimized the binary trace format, so that a C compiler produces
simple and fast assembler code.

Similar to the IntelPT trace format \cite{intelManual}, we record
byte-wise and use one bit to distinguish packed bit groups from other
trace elements: \lstinline|0b1*******| denotes a packed group, while
\lstinline|0b0*******| indicates (the first byte of) other trace
elements like \lstinline|C$n$| or \lstinline|J$n$|.  Trace elements
with an uppercase letter
$\in \{$\lstinline|A|$,\dotsc,$\lstinline|Z|$\}$ without a number are
written as-is to the trace.

Trace elements with a number \lstinline|$n$| are treated specially,
see the last line in Table~\ref{tab:bittraceformat}: For
\lstinline|J$n$| and \lstinline|F$n$|, we use \lstinline|0b011aaccc|
with extra bytes holding the number~\lstinline|$n$|. The
bits~\lstinline|aa| are used to distinguish between \lstinline|J| and
\lstinline|F|, the bits \lstinline|ccc| encode the count of the extra
bytes (either 1, 2, 4 or 8 bytes).  \lstinline|C$n$| is even more
compactly encoded as \lstinline|0b00ccxxxx| with \lstinline|cc| for
the extra bytes count (up to 4 bytes), leaving four bits
\lstinline|xxxx| to hold a part of the number \lstinline|$n$|. In
practice, even large software packages have less than a million
functions, so 20 bits suffice to store any function ID.
Nevertheless, we support up to 32 bits and the format is extendable.

To record bits, we use the byte-aligned format given in
Table~\ref{tab:bittraceformat} by aggregating up to~6 bit elements
using an accumulator variable, initialized with
\lstinline|0b11111110|. To record an~\lstinline|O|, a left shift
operation is used (resulting in \lstinline|0b1xxxxxx0|); to record
an~\lstinline|I|, a left rotate operation (resulting in
\lstinline|0b1xxxxxx1|). If the result is \lstinline|0b10xxxxxx|, all
6 bits have been collected and we write the accumulator to the
trace. When the next trace element is different from \lstinline|O| or
\lstinline|I|, we write the accumulator with less than 6 bits. In both
cases, we reinitialize the accumulator with \lstinline|0b11111110|.

\subsection{Recording Concurrent Processes}
\label{sec:async}

Race conditions can make the trace output unusable.  Therefore, each
trace records only a single process or thread.  For our recording
approach, two concurrent process scenarios do not require design
changes or performance penalties: either \emph{pause} recording or
perform \emph{asynchronous} recording in separate traces.  Recording
any kind of synchronization between threads is future work.

To split the current process, \textsc{posix} includes the function
\lstinline|fork()|. Our instrumented \lstinline|_FORK()| behaves as
follows (see Table~\ref{tab:list}): before forking, we record a fork
index and then pause trace recording. After forking, we resume
recording with a trace element \lstinline|O| in the parent process and
start recording with a trace element \lstinline|I| to a separate trace
file in the child process. When inspecting the parent's trace, we can
identify the child's trace using the recorded fork index.

It is possible to record an individual (\textsc{posix}) thread by
configuring the tracer to use thread-local storage.
When a process/thread is interrupted by an asynchronous signal
handler, we pause the recording in the handler to avoid race
conditions.
If desired, we can start an unrelated recording inside the handler.

Shared memory makes \emph{symbolic retracing} challenging
(Sect.~\ref{sec:find}): an unrecorded thread or process might have
written to a shared memory location, so the memory's contents are
volatile.

\subsection{Trace Ring Buffer, Direct Tracing, On-Line Compression}
\label{sec:trace-ring buffer}

Writing a trace ``byte by byte'' to disk is very inefficient, so we
collect the bytes in a buffer for periodic writing.  This is shown on
the left of Listing~\ref{fig:put}, where the function %
\lstinline|trace_write()| is called whenever %
\lstinline|trace_pos| becomes \lstinline|0| again.  We call this
\emph{direct tracing}.  However, even that has a performance impact,
so we implemented a second version without the \lstinline|if|: when
configured to record on a ring buffer, the trace is still
(temporarily) stored in memory.  This optimization is useful when disk
writing is done either in a second thread/process or only in the event
of a crash for a bug report.
For the ring buffer version on the right of Listing~\ref{fig:put}, we
use an unsigned 16~bit counter \lstinline|uint16_t trace_pos|.  When
incrementing \lstinline|trace_pos| from $65535$, the counter overflows
and we get back to $0$.

\begin{figure}[tb]
\captionsetup{name={Listing}} 
\caption{Put byte \lstinline|c| on the trace; \emph{left:} direct tracing, \emph{right:} ring buffer tracing}
\label{fig:put}
\begin{tabular}{l@{~}|@{~}l}
\begin{lstlisting}[basicstyle=\ttfamily\scriptsize,language=C,columns=flexible]
char trace_buf[BUF_SIZE];
int trace_pos;
#define TRACE_PUT(c)
   trace_buf[trace_pos] = (c);
   trace_pos = (trace_pos + 1) % BUF_SIZE;
   if (trace_pos == 0) trace_write();
\end{lstlisting}
\begin{lstlisting}[basicstyle=\ttfamily\scriptsize,language=C,morekeywords={uint16_t},escapechar=@,columns=flexible]

\
\
\ @\mbox{}@ @\mbox{}@
@\mbox{}@
\end{lstlisting}
&
\begin{lstlisting}[basicstyle=\ttfamily\scriptsize,language=C,morekeywords={uint16_t},escapechar=@,columns=flexible]
char trace_buf[65536];
uint16_t trace_pos;
#define TRACE_PUT(c)
   trace_buf[trace_pos] = (c); @\mbox{}@ @\mbox{}@ @\mbox{}@ @\mbox{}@ @\mbox{}@ @\mbox{}@ @\mbox{}@ @\mbox{}@ @\mbox{}@
   trace_pos = trace_pos + 1;
@\mbox{}@
\end{lstlisting}
\begin{lstlisting}[basicstyle=\ttfamily\scriptsize,language=C,morekeywords={uint16_t},escapechar=@,columns=flexible]

\
\

@\mbox{}@
\end{lstlisting}
\end{tabular}
\end{figure}

We can use shared memory for the trace ring buffer, so we also
implemented trace compression (by using the \emph{zstd} framework) and
disk writing in a separate process.
This poses the challenge of how to perform synchronization between the
traced and the tracing process, because fine-grained synchronization
(for each written byte) is far too inefficient.  Therefore, we use
indirect synchronization via software page faults, a recent linux
feature called \lstinline|userfaultfd|: whenever the traced process
reaches the next block in the ring buffer, the tracing process is
notified and starts compressing and writing the just-finished block to
disk.
For an evaluation of the three tracing modes, see Sect.~\ref{sec:eva}.

\section{Evaluation of Trace Recoding}\label{sec:eva}

\begin{table}[tb]
  \caption{Benchmark results for different control flow tracing approaches}
  \label{tab:spec}
   \vspace{.2cm}
  \centering
  \begin{tabular}{@{} l | c | r r  r | r r r| r r r || r r | r r r@{}}
    & Base
    & \multicolumn{3}{l |}{Ring Buffer}
    & \multicolumn{3}{l |}{Compr.\ Rec.}
    & \multicolumn{3}{l ||}{Direct Recor.}
    & \multicolumn{2}{l|}{Base~ \lstinline|-O0|}
    & \multicolumn{3}{l@{}}{Path\,Trac.\,\cite{ControlFlowPostmortem}}
    \\
    \cline{2-16}
    & $\!$time %
    & \multicolumn{2}{|c}{time} & $\!$mem
    & \multicolumn{2}{|c}{time} & size
    & \multicolumn{2}{|c}{time} & size
    & \multicolumn{2}{|c}{time} & \multicolumn{2}{|c}{time} & $\!$mem
    \\
    & in\,s
    & in\,s & rel. & rel.
    & in\,s & rel. & GB
    & in\,s & rel. & GB
                                & in\,s & rel. & in\,s & rel. & rel.
    \\
    \hline
    500.perl
    & 309
    & 611 & 1.98 & 1.01
    & 624 & 2.02 & 6.5 &
                         837  & 2.71 & 193 %
                       & 651 & 2.10 & 870 & 1.34 & 1.01
    \\
    502.gcc
    & 242
    & 423 & 1.75 & 1.01
    & 446 & 1.84 & 5.6 &
                         558 & 2.31 & 76 %
                      & 594 & 2.45 & 778 & 1.31 & 1.00
    \\
    505.mcf
    & 347
    & 410 & 1.18 & 1.00
    & 443 & 1.28 & 11.0 &
                          537 & 1.55 & 90 %
                      & 601 & 1.73 & 685 & 1.14 & 1.00
    \\
    520.omnet
    & 355
    & 552 & 1.55 & 1.00
    & 523 & 1.47 & 3.7 &
                         508 & 1.43 & 21  %
                          & 1087 & 3.06 & ---   & --- & ---
    \\
    523.xalan
    & 345
    & 506 & 1.47 & 1.00
    & 524 & 1.52 & 1.9 &
                         842 & 2.44 & 290 %
                        & 1402 & 4.06 & --- & --- & ---
    \\
    525.x264
    & 190
    & 534 & 2.81 & 1.00
    & 615 & 3.24 & 5.0 &
                         709 & 3.73 & 95 %
                       & 1296 & 6.82 & 1569 & 1.21 & 1.00
    \\
    531.sjeng
    & 279
    & 464 & 1.66 & 1.00
    & 510 & 1.83 & 11.0 &
                          720 & 2.58 & 177 %
                        & 607 & 2.18 & --- & --- & ---
    \\
    541.leela
    & 432
    & 719 & 1.66 & 1.00
    & 802 & 1.86 & \,24.0 &
                            903 & 2.09 & 54 %
                        & 2016 & 4.67 & --- & --- & ---
    \\
    557.xz
    & 325
    & 465 & 1.43 & 1.00
    & 496 & 1.53 & 9.2 &
                         606 & 1.86 & 105 %
                     & 774 & 2.38 & 882 & 1.14 & 1.00
    \\
    \hline
    508.namd
    & 232
    & 260 & 1.12 & 1.01
    & 257 & 1.11 & 2.0 &
                         257 & 1.11 & 9 %
                                & 741 & 3.19 & --- & --- & ---
    \\
    510.parest
    & 483
    & 592 & 1.23 & 1.10
    & 598 & 1.24 & 0.7 & %
                         645 & 1.34 & 41 %
                                & 2167 & 4.49 & --- & --- & ---
    \\
    511.povray
    & 404
    & 742 & 1.84 & 1.01
    & 964 & 2.39 & 10.0 &
                          1220 & 3.02 & \,402 %
                                & 1215 & 3.01 & --- & --- & ---
    \\
    519.lbm
    & 243
    & 252 & 1.04 & 1.00
    & 250 & 1.03 & 0.0 & %
                         251 & 1.03 & 2 %
                                & 252 & 1.04 & 415 & 1.01 & 1.00
    \\
    526.blender
    & 277
    & 388 & 1.40 & 1.01
    & 403 & 1.45 & 5.0 & %
                         440 & 1.59 & 61 %
                                & 816 & 2.95 & --- & --- & ---
    \\
    538.imagick
    & 428
    & 593 & 1.39 & 1.00
    & 658 & 1.54 & 2.0 & %
                         712 & 1.66 & 143 %
                                & 1166 & 2.72 & 1356 & 1.16 & 1.00
    \\
    544.nab
    & 411
    & 425 & 1.03 & 1.01
    & 428 & 1.04 & 4.0 &
                         451 & 1.10 & 34
                                & 702 & 1.71 & 751 & 1.07 & 1.01
    \\
    \hline %
    Median
    &
    & & 1.45 & 1.00
    & & 1.52 &
    & & 1.76 &
                                & & 2.84 & & 1.15 & 1.00
    \\
  \end{tabular}
\end{table}

We measured the overhead of control trace recording using the
\textsc{spec cpu(r)} benchmark \cite{SPECcpu2017}, see
Table~\ref{tab:spec}.
We ran the tests on a machine with~12 cores (\textsc{xeon} E5-2643)
and 64\,GB RAM running Debian~12.2; for details, see our artifact
\cite{RecordingArtifact}.  All tests were executed at least twice, to
confirm that variations in runtime are negligible.  (This is the usual
procedure for reportable \textsc{spec cpu(r)} benchmarks.)
Column \enquote{Base} gives the runtime for the uninstrumented
programs, compiled with optimization level \lstinline|-O3|. The
results for unoptimized compilation are given in
\enquote{Base~\lstinline|-O0|}).

To be able to use our recording tools in a productive system to assist
with bug reporting \cite{REPT}, we need to look at the overhead of
recording to a ring buffer; only when the system crashes, we report
the current ring buffer's contents.  For this use case, we do not have
a significant memory overhead:
In column ``Ring buffer'' of Table~\ref{tab:spec}, we give the memory
overhead ratio of the maximum resident set size for each benchmark of
our ring buffer version.  We observe that all memory overheads are
below 1\,\%, except for 510.parest, where the instrumented version
uses 44\,MB more memory.

Table~\ref{tab:spec} lists the time overhead for the ring buffer as
well as disk recording in compressed or direct form.
The compressed recording is done by writing a shared ring buffer
in a separate process to the disk (see Sect.~\ref{sec:trace-ring buffer}),
using (implicit) synchronization via page faults.
That synchronization requires Linux kernel $\ge$~5.19 (see \lstinline|man 2 userfaultfd|).
In the separate process, we enabled trace compression with \emph{zstd} level~3.
While the synchronization is highly platform-dependent, we still give the results in column
\enquote{Compr.\ Rec.} in Table~\ref{tab:spec}.

We also benchmarked a state-of-the-art path tracing tool called
\emph{csi-cc} \cite{ControlFlowPostmortem} that works by instrumenting
the llvm intermediate compilation of the source code.  As a path
tracing approach on the llvm intermediate representation, it should be
source language independent; however, the front-end seems to support
only C input.  Therefore, we could not benchmark the C++ programs in
Table~\ref{tab:spec} with path tracing
\cite{ControlFlowPostmortem}. The available results are given in
column \enquote{Path Trac.}.

The median time overhead of our ring buffer version is 45\,\%, with an
overhead below 5\,\% for 519.lbm and 544.nab.  On the other hand, the
overhead of 525.x264 is quite high (181\,\%), which seems to be
related to compiler optimization (compare \lstinline|-O3| optimized
\enquote{Base} and unoptimized \enquote{Base~\lstinline|-O0|}).

Path tracing \cite{ControlFlowPostmortem} is comparable to the ring
buffer version, as both use instrumentation and keep the trace only
temporarily in memory. As we can see, path tracing
\cite{ControlFlowPostmortem} performed better in all benchmarks
(median 1.15) than our ring buffer version (median 1.45).  However, to
make the recording useful for debugging, one has to \emph{disable}
compiler optimizations with the compiler flag \lstinline|-O0|, which
is also mentioned in \cite{ControlFlowPostmortem}.  Therefore, the
\emph{absolute} time for each benchmark for our ring buffer recording
was less than the \lstinline|-O0| compiled baseline for
\cite{ControlFlowPostmortem}.

For the instrumented version with disk writing, 511.povray has worst
overhead (202 \%), likely caused by the relatively large trace size
(402 GB).

Another dataset using an old \textsc{spec} benchmark suite is in
\cite{BallL96}. Meanwhile, the \textsc{spec} benchmark changed
considerably and the tools used then are unavailable, so a direct
comparison is difficult. Nevertheless, we note that our overhead ratio
is still reasonable: At worst 2.81\,x and with a median of 1.45\,x for
the ring buffer implementation.  In \cite{BallL96}, some overheads are
above~1.5\,x.

\section{Retracing}\label{sec:replay}

The usage of a recorded control flow trace depends on the intended
scenario.  Because only the control flow is given, we can only
partially reconstruct a program run (no memory states); we call this
\emph{retracing}.

\begin{definition}
  With \emph{retracing}, we mean any form of partial reconstruction of
  a program run, given a recorded control flow trace, the source code
  of the program, and additional data saved during instrumentation
  (such as function IDs).
\end{definition}

We define two fundamental variants of retracing called \emph{abstract
  retracing} and \emph{symbolic retracing}, depending on whether we
want to reason about memory or not.  \emph{Abstract retracing} (called
\enquote{abstract execution} in \cite{Larus90}, not to be confused
with \cite{SH24}), disregards the memory state and relies solely on
the control flow structure. %
Thus, abstract retracing is purely syntactic and can be used to
convert between different trace formats or to print the executed line
numbers.
In contrast, \emph{symbolic retracing} is based on symbolic execution.
The symbolic execution engine's SMT solver can reason about variable
values.
For example, the solver can synthesize variable values that lead to
the same trace (see \emph{Instantiation of Symbolic Trace} in
Sect.~\ref{sec:intro}) or check assertions for \emph{all} potential
variable values along the trace (\emph{Symbolic Testing} in
Sect.~\ref{sec:intro}). In the following, we look at a number of
retracing approaches and their applications in greater detail.

\subsection{Debugging along a Trace}
\label{sec:vis}

  After collecting a trace, it is natural to visualize the executed
  statements directly in the source code.  For loops, we would only
  visualize one loop iteration at a time, which can be selected
  interactively.  And for (recursive) method calls and returns, we can
  navigate by clicking on the function/call return.

We expect that the debugging experience in IDEs could be greatly
improved by control flow visualization---a debugging approach called
\emph{timeless debugging}~\cite{trcview}.  For a \emph{source-level}
timeless debugging tool, see \cite{PyTrace}.  Current IDEs, such as
VisualStudio or CLion, support reverse debugging, but not timeless
debugging.

\begin{figure}[tb]
  \caption{ProRunVis \cite{ProRunVis}: Debugging a control flow trace in Java}
  \label{fig:ProRunVis}
  \centering
  \includegraphics[width=.7\textwidth]{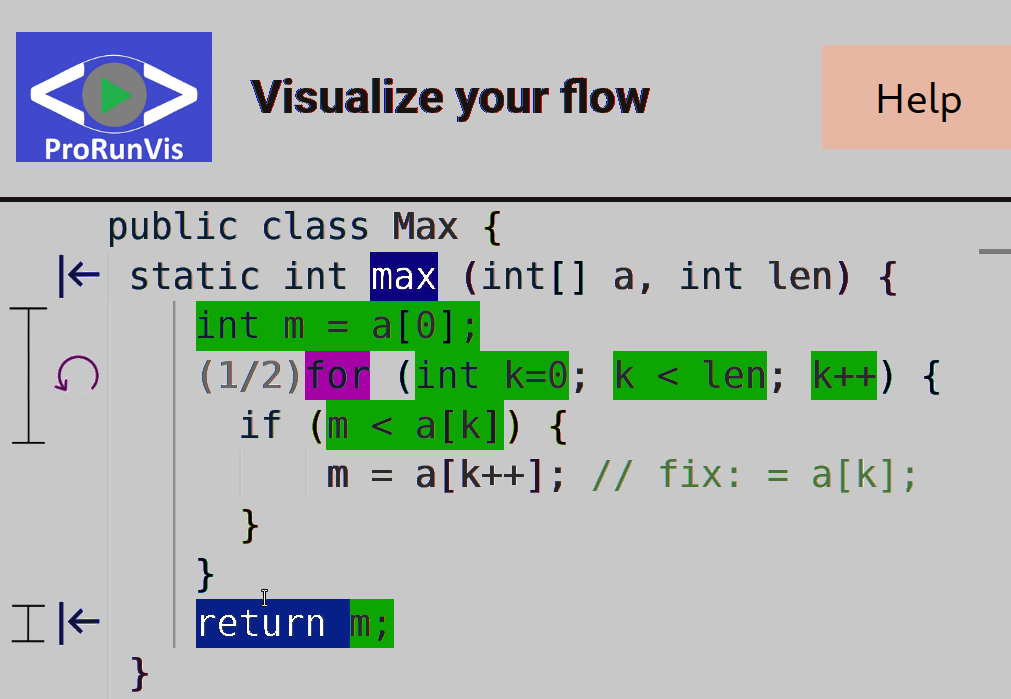}
\end{figure}

For timeless debugging of recorded control flow traces we developed
our own tool ProRunVis \cite{ProRunVis}.  \emph{Abstract retracing} is
used to reconstruct executed line numbers and column positions.
Fig.~\ref{fig:ProRunVis} shows
a screenshot of the \lstinline|max()| example (Java version) from
Sect.~\ref{sec:demo} (use \cite{ProRunVisExamples} to run it).  The
executed code is highlighted either green, blue, or purple: loop
keywords are purple and the blue color indicates interactive links
where execution jumps to a different code position.

The visualization shows one iteration of the \lstinline|for|-loop at a
time.  Different iterations can be selected by clicking on the purple
\enquote{\lstinline|for|}.
 Other loop keywords such as \lstinline|while| are also highlighted
 in purple.
The \lstinline|(1/2)| next to the loop indicates that the first out of
two iterations is currently visualized.
By clicking on a \lstinline|return| or on the method name, we can go
back to the method that called \lstinline|max()|.  Or we can click on
a method call to jump to the trace inside the method.

In the introduction, we mentioned privacy issues with automatic bug
reports. In \cite{BetterBugReports}, it was observed that the control
flow is less privacy sensitive than memory dumps.
In a later paper \cite{REPT}, IntelPT hardware control flow traces
\emph{and} memory dumps were used, which solved overhead issues,
but now the privacy is \emph{worse} than memory dumps only.
We believe that memory dumps are not really necessary, 
when instantiation is used to find plausible values for inputs and program
variables to instantiate the trace. However, integrating this in ProRunVis
and the evaluation of different debugging scenarios is future work.

Nevertheless, even with control flow trace recording only, privacy
concerns remain. We do not claim that our approach guarantees
privacy requirenments out of the box---in some cases, confidential
variable values can be exactly reconstructed from the control flow.
In these cases, we should limit\footnote{We thank an anonymous reviewer for pointing this out!} the recording to scenarios in which
\begin{enumerate*}[label=(\arabic*)]
\item only concrete input data is considered to be confidential (personal/privacy-critical)
\item the trace recording does not leak any information (no side channels), and
\item for each trace, there are enough combinations of inputs that
could have triggered the trace so that, statistically, no critical data can be recovered.
\end{enumerate*}
If these key points cannot be guaranteed in some parts of the software,
we could pause/resume trace recording using the macros \lstinline|_PAUSE(ctx)|
and \lstinline|_RESUME(ctx)| from Sect.~\ref{sec:inst}.

\subsection{Symbolic Retracing Approaches}
\label{sec:find}

In \cite{RecordingExamples}, we experimented with different symbolic execution tools and
implemented various symbolic retracing approaches:
\begin{enumerate*}[label=(\arabic*)]
\item\label{item:approach0} use abstract retracing as a preprocessor
  to syntactically unroll a program;
\item\label{item:approach1} use filtering on top of symbolic
  execution;
\item\label{item:approach2} use assumptions in the source code;
\item\label{item:approach3} modify the symbolic execution rules that
  govern how branching is performed.
\end{enumerate*}
For the first and third approach, we can use---without modification---any
symbolic execution tool supporting assumptions as code annotations.
The last approach requires tool modification, but performance-wise it
is expected to be superior.
We sketch how each approach can be implemented:

\subsubsection{(1) Unrolling using Abstract Retracing.}

Given a trace, we use abstract retracing to syntactically unroll a
program into a straight-line program without branching.
The guards of any conditional or loop statement are refactored into
assume statements. See the right of Listing~\ref{fig:retrace_sample}
for an example.
Now one can use any symbolic execution tool with support for assume
statements.

\begin{figure}[tb]
\captionsetup{name={Listing}}
\caption{Retracing example.
 \emph{Left:} instrumented source code,
 \emph{middle:} with assumptions for symbolic execution, %
 \emph{right:} unrolled for the trace \lstinline|OIIO|}
\label{fig:retrace_sample}
\begin{tabular}{@{}l|l|l@{}}
\begin{lstlisting}[basicstyle=\ttfamily\scriptsize,numbers=none,language=C,columns=flexible]
if (b$_1$) { _IF
    code$_1$;
} else { _ELSE
    code$_2$;
}
while (b$_2$) { _LOOP
    code$_3$;
} _LOOP_END
\end{lstlisting}
 ~&~ 
\begin{lstlisting}[basicstyle=\ttfamily\scriptsize,language=C,columns=flexible]
if (b$_1$) { assume(TRACE_CMP('I',0)); trace_idx += 1;
    code$_1$;
} else { assume(TRACE_CMP('O',0)); trace_idx += 1;
    code$_2$;
}
while (b$_2$) { assume(TRACE_CMP('I',0)); trace_idx$\,$+=$\,$1;
    code$_3$;
} assume(TRACE_CMP('O',0)); trace_idx += 1;
\end{lstlisting}
  & ~
\begin{lstlisting}[basicstyle=\ttfamily\scriptsize,language=C,columns=flexible]
assume(!b$_1$); {
    code$_2$;
}
assume(b$_2$); {
    code$_3$;
} assume(b$_2$); {
    code$_3$;
} assume(!b$_2$);
\end{lstlisting}
\end{tabular}
\end{figure}

\subsubsection{(2) Step-Wise Symbolic Execution with Filtering.}

This approach uses a symbolic execution tool in a similar manner than
a debugger: one sets a breakpoint for every trace decision.  At every
breakpoint encountered during symbolic execution, one filters out the
execution paths that took a different decision from what was recorded
in the trace.
We implemented this on top of the angr tool \cite{angr}.  Trace macros
are translated to write trace elements to a temporary variable
of type \lstinline|struct trace_elem|, compare Section~\ref{sec:traceelem}.
After each write to the tempory variable, we add a call to the no-op function
\lstinline|void retrace_breakpoint(void) {}|. We use that function's
memory address to set a breakpoint. Whenever we encounter that breakpoint
during symbolic execution, we know that we just passed a recorded trace element.
We constrain the memory of the tempory
variable with the respective recorded trace element using
angr's API for memory inspection.
The constraint is added to the symbolic execution's path condition.

A mismatch of recorded and temporary trace element leads to an
unsatisfiable path condition.
After filtering out all states with unsatisfiable path conditions,
symbolic execution is resumed.
Ideally, there would be exactly one state at a time with a satisfiable
path condition. However, because of compilation optimizations and custom
implementations of system calls in angr, there can also
be multiple satisfiable states, growing exponentially in the worst
case.

\lstset{basicstyle=\ttfamily\small}
\subsubsection{(3) Using Assumptions.}

For this approach, we supplement the software to\linebreak retrace with
the recorded trace as a constant variable \lstinline|trace| of
type\linebreak \lstinline|struct trace_elem[]|. For
the current position within the trace, we use a global variable
\lstinline|trace_idx|.
\emph{Assume} statements are then used to enforce that only the
recorded trace is followed. Instrumented macros are translated into
\smallskip

\indent\lstinline|assume(TRACE_CMP(letter,number));|\\
\indent\lstinline|trace_idx$\,$+=$\,$1;|
\smallskip

\noindent
where the expression \lstinline|TRACE_CMP(l,n)| is defined as:\smallskip

\indent\lstinline|trace[trace_idx].letter == l && trace[trace_idx].num == n|
\smallskip

A code instrumentation example is given in the middle of
Listing~\ref{fig:retrace_sample}.
\lstset{basicstyle=\ttfamily\footnotesize} Retracing can be done by
any symbolic execution tool with assume statement support: We used
\textsc{cbmc} \cite{cbmc,cbmcPATH} for C and KeY \cite{lncs10001} for
Java.  Symbolic execution follows all control flow branches, with the
respective assumptions added to the path condition.  Whenever the
followed path differs from the recorded trace, the corresponding
assumption and hence the path condition becomes unsatisfiable, which
should cause the tool to stop exploring that path.

However, in
practice, symbolic execution tools implement different
strategies/heuristics for path exploration, state merging, and boolean
constraint simplification.
Expensive constraint solving for early detection of unsatisfiable
path conditions might be replaced by light simplification and repeated
state merging of possibly unsatisfiable states. Hence, this approach
does not necessarily prevent path explosion, depending on the
symbolic execution tool.

\subsubsection{(4) Modified Symbolic Execution.}

Unrolling the input as in the first approach is tool-independent, but
if one has control over the symbolic execution engine, one can go a
step further and modify the tool's symbolic execution rules that
govern branching.  We also implemented this for \textsc{cbmc}
\cite{cbmc,cbmcPATH} and KeY \cite{lncs10001}.

\textsc{cbmc} translates source code into a \textsc{goto}-program, an
intermediate representation with conditioned gotos, variable
assignments, calls and returns. Only for the conditioned gotos, there
is branching: if the condition is true, one follows the goto.
There are more goto decisions than tracing decisions in our trace
format: for example, while-loops are translated into \emph{two} gotos,
one at the beginning, and one at the end of a loop iteration.  Our
implemented prototype uses abstract retracing to translate from our
trace format into goto decisions.
We expect this technique to be faster than the previous ones for two
reasons: First, symbolic execution will not explore any path outside
the given trace as the other approaches do.  Second, we skip
satisfiability checks on the path condition: the recorded run is a
witness. %

\begin{figure}[tb]
  \caption{Standard \lstinline|ifElse| and modified
    rule \lstinline|traceIfElse| in KeY (simplified) %
    }
  \label{fig:modifelse}
  \vspace{-.5cm}
  \centering \scriptsize
    \begin{align*}
      &\seqRule{\scriptsize\java{ifElse\!}}{%
      {\Rightarrow~}\mathit{if}~b~\\
      \phantom{\Rightarrow~}\mathit{then}~\dlf{ p }\phi~\\
      \phantom{\Rightarrow~}\mathit{else}~\dlf{ q }\phi}{%
      \Rightarrow~\dlf{ if (b) p else q }{\phi}}
      &~~~~~~~~
        &\seqRule{\scriptsize\java{traceIfElse\!}}{%
        \java{b} \leftrightarrow \java{traceIf(Trace.idx)}\\
      ~~~~~~\Rightarrow\\
      \mathit{if}~b\\%
      \mathit{then}~\{\java{Trace.idx := Trace.idx+1}\} \dlf{ p }\phi\\
      \mathit{else}~\{\java{Trace.idx := Trace.idx+1}\} \dlf{ q }\phi}{%
      \Rightarrow~\dlf{ if (b) p else q }{\phi}}
    \end{align*}
  \vspace{-.5cm}
\end{figure}

The prototype for the deductive Java
verifier KeY 
uses a global variable \lstinline|int Trace.idx| to point to the
current trace position during retracing and a predicate
\lstinline|traceIf(int)| to denote the trace decision at a given
index: \lstinline|traceIf(i)| holds whenever the if-branch (or the
loop body) is taken at the current trace index \lstinline|i| and
$\lnot$\lstinline|traceIf(i)| otherwise.
The standard calculus rule for if/else in KeY and the modified one for
retracing decisions are given in Fig.~\ref{fig:modifelse}.

\subsection{Symbolic Testing Example}
\label{sec:demo}

We demonstrate symbolic testing with an example, see
Table~\ref{tab:maxbuggyAss}. As an oracle, we add
\lstinline|text_max()| which calls \lstinline|max()| in
Line~\ref{lst:callmax}. The \lstinline|main()| function (not shown)
calls \lstinline|test_max()| with 100 random arrays between one and
four elements. Function \lstinline|max()| has a bug in
Line~\ref{lst:bug}.

Our instrumentation tool and other scripts are available online
\cite{SrcTracer}, including documentation of scripts for
instrumentation and retracing with assertion checking.  The script
\lstinline|instrumenter.py| is used to instrument pre-processed C
files.  When executing an instrumented binary, we record the resulting
trace in a file with the unique name \lstinline|name.trace|.  For our
experiments, we created a script \lstinline|print_trace.py| to print
the trace in human-readable form and a script
\lstinline|find_in_trace.py| to report all locations of recorded calls
to a given function in a given trace. We can also use these locations
and start retracing there.  For retracing, we used the implementations
described in Sec.~\ref{sec:find}.

  There are two options for retracing: the first implementation
  uses the symbolic execution framework angr \cite{angr} and approach
  (1) from Sec.~\ref{sec:find}.  In retrace mode, the instrumented
  software is compiled to call a function named
  \lstinline|retrace_breakpoint()| for every branching decision. The
  script \lstinline|retrace.py| puts a breakpoint there. After hitting
  the breakpoint, the current trace element is compared.

\begin{table}[tb]
  \caption{Symbolic testing results of buggy \lstinline|max()|}
  \label{tab:maxbuggyAss}
  \begin{tabular}{p{.55\linewidth} p{.45\linewidth} }
\begin{lstlisting}[numbers=left,language=C,escapechar=!,basicstyle=\ttfamily\footnotesize,columns=flexible,xleftmargin=2em,numbersep=5pt]
int max (int a[], int len) {
   int m = a[0];
   for (int k=0; k < len; k++) {
      if$\,$(m$\,$<$\,$a[k]) {
         // fix: m = a[k];
         m = a[k++];  !\label{lst:bug}!
      }
   }
   return m;
}
void test_max (int a[], int len) {
   int m = max(a, len); !\label{lst:callmax}!
   for$\,$(int j=0; j$\,$<$\,$len; j++) {
      assert$\,$(m >= a[j]);
   }
}
\end{lstlisting}
 &   \lstset{basicstyle=\ttfamily\footnotesize}
 
~ \linebreak   
\begin{tabular}{l @{~}||@{~} r @{~}|@{~} r }
Version & buggy & fixed \\
\hline
Number of tests		  & 100 & 100 \\
Failed traditional tests &  12 &   0 \\
Failed symbolic tests &  53 &   0
\end{tabular}
\lstset{basicstyle=\ttfamily\footnotesize}
\end{tabular}
\end{table}

To fix the bug in \lstinline|max()| replace \lstinline|m = a[k++]|
with \lstinline|m = a[k]| in Line~\ref{lst:bug}.  To use the oracle,
we symbolically executed all partial traces of \lstinline|test_max()|.
The results are in Table \ref{tab:maxbuggyAss}. With traditional
testing, the assertion is violated twelve times in 100 calls of
\lstinline|max()|. In symbolic testing, retracing \lstinline|max()|
reports a violation in 53 cases.  This indicates that symbolic testing
is much more sensitive than traditional testing.

Retracing all 100 traces of \lstinline|max()| with
\lstinline|retrace.py| took around 17 secs on the system described in
Sect.~\ref{sec:eva}---ca.\ 100 times more than the runtime. However,
the recorded traces are \emph{much smaller} than the input array
(three bytes for a trace \lstinline|CaIOIOIOIOO|, vs.\ 20 bytes for
\lstinline|int len = 4, int arr[4]|). Furthermore, the input might
contain confidential information, so saving and using a control flow
trace rather than input data can close a privacy issue in the spirit
of \cite{BetterBugReports}.

\subsection{Partial Verification Example}
\label{sec:partial-verification}

Deductive verification tools can provide formal proofs that a given
program fulfills its specification for \emph{all} inputs.  However,
writing formal specifications, including method contracts, auxiliary
specifications for helper methods, and loop invariants is a difficult
task requiring expertise.  We propose to reduce the specification gap
by replacing (some) auxiliary specifications with partial traces which
can be easily recorded by our tools.

We implemented this approach in KeY~\cite{lncs10001}, a deductive
verification tool for Java that uses contracts written in the
specification language JML \cite{JMLv2}.  For the Java
instrumentation, we use JavaParser.  The trace recording follows the
same principle as in C, but we only utilize the text trace.

Listing~\ref{lst:example_key} gives the method contract for
\lstinline|sort()| from Sect.~\ref{sec:intro}. In the precondition
(\lstinline|requires| keyword), we formulate that \lstinline|len| is
within the array bound. The first postcondition (\lstinline|ensures|
keyword) expresses that the array is sorted until \lstinline|len|
after the method call, using quantification over all array elements
within the bounds.  The second postcondition specifies that the
elements of the sorted array are a permutation of the input array
(function \lstinline|\mset| constructs a multiset from the array
elements and compares it to the \lstinline|\old| version in the
pre-state).  In \lstinline|assignable|, we list the memory locations
changed by the method.

\begin{figure}[tb]
\captionsetup{name={Listing}}
\caption{Contract and trace assumptions for partial verification of insertion sort}
\label{lst:example_key}
\begin{lstlisting}[%
%label={lst:example_key},caption={Method contract and trace assumptions for partial verification of the insertion sort example.},captionpos=t,
numbers=left,basicstyle=\ttfamily\footnotesize,xleftmargin=2em,numbersep=5pt,escapechar=§]
/*@ public normal_behaviour                                       
     requires len < a.length;                                      
     ensures (\forall int k; 0$\,$<$\,$k$\,$<$\,$len; a[k-1] $\scriptscriptstyle\le$ a[k]);
     ensures  \old(\mset int k; 0$\,{\scriptscriptstyle\le}\,$k$\,$<$\,$len; a[k])
               == (\mset int k; 0$\,{\scriptscriptstyle\le}\,$k$\,$<$\,$len; a[k]);
     assignable a[*], Trace.idx;
  @*/
static void sort(int[] a, int len) {
   if (len <= 1) {
      return;
   }
   /*@ assume \dl_traceAfter(Trace.idx, "10100")§\label{sort:ass1}§
            || \dl_traceAfter(Trace.idx, "110100");§\label{sort:ass2}§
     @*/
   for (int k = 0; k < len; k++) {  §\label{sort:for1}§
      int i; int v = a[k];
      for (i = k; i > 0 && v < a[i-1]; i--) { §\label{sort:for2}§
         a[i] = a[i-1];
      }
      a[i] = v;
   }
}
\end{lstlisting}
\end{figure}

For full deductive verification of the sort method, one has to come up
with two non-trivial loop invariants for the \lstinline|for|-loops in
Lines~\ref{sort:for1} and~\ref{sort:for2}.
In contrast, our approach here is to verify partially.  We use an
\lstinline|assume| in Line~\ref{sort:ass1} to restrict the
verification of the loops to just the two traces \lstinline|IOIOO| and
\lstinline|IIOIOO|.
The macro \lstinline|traceAfter()| is translated into a conjunction
over literals of the form \lstinline|traceIf()| and
$\lnot$\lstinline|traceIf()| (see Sec.~\ref{sec:find}(4)).  In the
example, the first disjunct in the assumption is equivalent to the
formula \lstinline|traceIf(k)| $\land$ $\lnot$\lstinline|traceIf(k+1)|
$\land$ \lstinline|traceIf(k+2)| $\land$
$\lnot$\lstinline|traceIf(k+3)| $\land$
$\lnot$\lstinline|traceIf(k+4)|,
where \lstinline|k| is the value of \lstinline|Trace.idx| when the
assumption is executed.
\lstset{basicstyle=\ttfamily\footnotesize}

In the supplement \cite{RecordingExamples}, we experimented with a
production-quality sorting algorithm called \emph{dual pivot
  quicksort}, part of the JDK. A formal correctness proof was
previously done with KeY \cite{DualPivotKeY}, but it required
considerable manual effort: every loop had to be annotated with a
highly non-trivial, hand-crafted loop invariant, some source code
refactoring was necessary, as well as proof scripts, to achieve
automation.  With our tool, we can \emph{fully automatically} record
one trace at a time and verify it, using a \emph{generic} method
contract for sorting algorithms, similar to the one shown in
Listing~\ref{lst:example_key}.

We executed and traced the sorting algorithm with an array of nine
elements. Arrays of at most that length are typically more than
sufficient to achieve full condition coverage of test
suites. Validating the trace against the method contract was fully
automatic. It resulted in 162,858 proof nodes and took 335 seconds
(with the same system as reported in
Sect.~\ref{sec:eva}). Importantly, we did \emph{not need any auxiliary
  specifications} such as loop invariants.

This shows that \emph{partial verification} has the potential to
overcome the specification and automation bottleneck of deductive
verification while \emph{retaining the ability to find bugs}.
Like bounded model checking (BMC) \cite{cbmc}, partial verification
explores one \emph{part} of a program's state space; however, while
BMC explores all states until a finite unrolling depth, partial
verification explores the state space related to a given control flow
trace.

\section{Related Work}\label{sec:review}

\subsubsection{Deterministic Record and Replay.}

  \emph{Record and replay} are sometimes thought of as too slow to be
  useful, which was certainly true for older implementations. The
  original \emph{omniscient debugger} had a slowdown of 7x (up to to
  300x in some cases), with only 20 seconds until the recording filled
  the entire address space of 2GB \cite{DebuggingBackwards}. The
  current \emph{full record} implementation of the GNU debugger GDB
  \cite{GDB} is also observed to be quite slow, requiring much more
  memory than other approaches. The big time and space overhead seems
  to be caused by \emph{every variable assignment} being recorded.

As an optimization, only the interface to the OS needs to be
recorded. This is done by the \emph{RR} debugger \cite{rr} and
\emph{Arnold} \cite{EideticSystems}, with a run time overhead around
1.5x and 1.08x, respectively.
However, these tools are highly OS and platform dependent: RR runs
only on Linux with selected processors, while Arnold requires a custom
Linux kernel.  Other implementations \cite{liblog,R2RecordReplay} are
more portable but require prior manual selection of all interface
functions to record.  Another range of tools
\cite{QEMU12,simics,TimeTravelVM,ExecRec} record at the interface to
virtualized hardware, but they are prone to the same restrictions.
Moreover, the recorded program runs depend on the compiled
applications, so debugging higher-level source code can be
challenging.

\subsubsection{Control Flow Trace Recording.}%

Early techniques to store memory addresses \cite{Smith77} for each
instruction were improved in \cite{TracingSharedMem,Larus90} by having
fewer \emph{save points} where an address is stored, reducing size and
run time overhead. In our simplified view, one stores an address only
when the control flow is branching. However, modern 64 bit addresses
are still 8 bytes long. One can save bytes by storing only the
difference to a previous address \cite{Samples89}. But when a branch
in the control flow has only two alternatives, we need only one bit to
make a distinction: \emph{bit tracing} just concatenates these bits,
while an address trace is still needed to record the remaining
addresses, as discussed but not implemented in~\cite{BallL94}.

In~\cite{BallL96}, an alternative to bit tracing is presented. That
method works procedure-wise by encoding acyclic segments of the
control flow path with numbers. Cycles are encoded as an array of
segment numbers. The numbers are computed via instrumentation by
placing \emph{add}-instructions in some, but not all branches.
  From \cite{BallL96}:
  \begin{quote}
    It is easy to see that bit tracing uses the minimal number of bits
    necessary to distinguish paths. For simple control-flow graphs,
    such as a chain of if-then-else statements, bit tracing, like our
    approach, produces a compact representations of paths. However, in
    general, bit tracing may not yield the most compact
    representations of paths possible.
  \end{quote}
We find this claim problematic.  Consider the example in
\cite[Fig.~2]{BallL96}: six different acyclic paths are needed, so
3~bits per iteration. With bit tracing, we need 3~bits for each
iteration beginning with {\footnotesize\texttt{AB}} and 2 bits for
each iteration beginning with {\footnotesize\texttt{AC}}. Hence, in
the example they provide, bit tracing is more efficient.  However, in
practice, the difference is negligible.

Some processors provide hardware support for control flow
tracing. ATUM~\cite{ATUM} can record address traces on some processors
with a modified microcode. IntelPT \cite{intelManual} uses a mix of
bit and address tracing, which inspired our own approach. ARM Embedded
Trace Macrocell seems to provide similar functionality \cite{REPT}.

Full software-based control flow traces are produced, for example, by
\cite{PartialReplayLongRunning,ControlFlowPostmortem,TinyTracer}. In
practice, however, software-based control flow tracing often does not
record the full trace. Although an early approach \cite{Larus90}
records the full trace, current GCC versions only allow \emph{function
  trace} recording by instrumentation \cite{GCCinstru}. This is done,
for example, by the \texttt{ftrace} utility.
Because of calling conventions, one can also get the more limited
\emph{backtrace} from the stack for free.

The problem with all mentioned implementations is that they are either
platform dependent (IntelPT, \ldots) or contain only partial
information (backtrace, functions).

\subsubsection{Replay Techniques.}%

Many deterministic replay techniques like GDB, RR, simics and UndoDB
use GDB's debugging frontend. This also includes a functionality for
\emph{reverse execution} \cite{TimeTravel,DebuggingBackwards}.
This approach has a downside: The software needs to be compiled with
debugging info and turned-off optimization, resulting in a major
performance penalty (see Section~\ref{sec:eva}).

  Recall that we defined retracing as any kind of partial
  reconstruction of a program run using a trace.  When we do not need
  (symbolic or concrete) program states, we can use a simple retracing
  approach called \emph{abstract retracing} \cite{Larus90}. GDB is
  capable to retrace an IntelPT trace, by similarly abstracting away
  any memory content.

 \emph{Symbolic execution} \cite{baldoni2018survey} does not need any
 concrete input, unlike normal (concrete) execution. Instead, we
 leave symbolic input values unconstrained whenever a concrete value
 is missing. For every program variable, we might get a more complex
 symbolic expression together with some constraints that occur during
 symbolic execution. For example, if we symbolically execute the
 assignment \lstinline|x = 4 * y| and \lstinline|y| has the symbolic
 value $y_0$, we get the symbolic value $4\cdot y_0$ for
 \lstinline|x|. When a branching point is reached, symbolic execution
 splits into multiple control flow paths, resulting in a symbolic
 execution graph in contrast to the single control flow path of a
 concrete execution. The branching condition is added to the
 constraints of the current path. An SMT solver is used on these
 constraints to filter out infeasible paths.  Traditional symbolic
 execution has the problem of path explosion: A single for loop with
 a nested if could lead to an exponential number of paths.

 In our case, we avoid path explosion by following the execution path
 of the recorded trace only. Other execution paths can simply be
 dropped without consulting the SMT solver. We still use the SMT
 solver to manage and simplify constraints along our traced execution
 path.

The idea of combining symbolic execution with a recorded control flow
trace is not new: as automatic bug reports might contain private
information, it was suggested to recreate a concrete execution based
on trace recording and symbolic retracing
\cite{BetterBugReports}. Interestingly, they do not record the trace
directly; instead, they record \emph{all} inputs. After a crash
occurred, the trace record is created by restarting the execution with
the recorded inputs. The retracing uses symbolic execution along the
recorded trace. During symbolic execution, the SMT solver synthesizes
new inputs---the bug report will only contain these synthetic inputs
that contain much less private information. Directly recording the
trace during original execution was discussed in
\cite{BugRedux}. Incidentally, to perform such a recording in practice
(based on IntelPT), was only reported around ten years later
\cite{REPT}.

There is some work on recording and replaying traces of concurrent
programs, where deterministic recording would be difficult
\cite{ODR,PRES}.  The first tool to permit retracing of \emph{partial}
traces seems to be the bbr tool~\cite{PartialReplayLongRunning}.
Driller \cite{driller} uses symbolic retracing to combine fuzzing and
symbolic execution for test case generation. %
Some work has been done on replaying core dumps with backtraces
\cite{RETracer,ExecutionSynthesis} which can be challenging.

All mentioned tracing tools record a trace on assembler or (virtual)
machine code level. This means that one has the same problem as for
deterministic recording: The software needs to be compiled with
debugging info and turned-off optimization, to enable retrospective
debugging or testing. But our solution is simple: We record the trace
\emph{efficiently} at the \emph{source code level}.

\section{Conclusion and Future Work}\label{sec:conc}

Control flow trace recording is a software analysis technique that
lets one record the control flow of a program execution with full
precision, but without reference to any concrete execution state. In
consequence, any property that holds for a control flow trace of a
program, also holds for all inputs generating that trace. This is
relevant with respect to safety, because it generalizes a concrete run
to all runs with the same behavior. It can also be relevant with respect
to privacy, because control flow traces do not leak concrete
values (but see the discussion in Section~\ref{sec:vis}).

In the present paper, we make two main contributions. One concerns the
\emph{implementation} of control flow tracing, the other its
\emph{usage}:
\begin{enumerate}%
\item We showed that control flow trace recording can be implemented
  efficiently by automated instrumentation of program source code. Our
  benchmark based on realistic C/C++ programs results in a runtime
  overhead of typically below 50\,\%, so even tracing of interactive
  programs is feasible. The instrumentation approach means that no
  dedicated compiler, runtime environment or processor architecture is
  necessary. The method is highly portable and transferable to other
  programming languages.
\item\label{item:cfimpl} A control flow trace of a given program
  execution makes it possible to retrace that execution, i.e.\ to
  partially or completely reconstruct a run with concrete or with
  symbolic values. We demonstrated the usefulness of retracing along
  several case studies:
  \begin{enumerate}%
  \item ProRunVis realizes a source-level
    \emph{timeless debugging} tool wherein control flow is visually rendered
    in the source code. The interactive navigation follows
    calls, returns, and loop iterations.
  \item We presented different approaches how control flow traces
    can be used to reconstruct program runs
    in connection with symbolic execution tools.
    This is \emph{symbolic retracing}.
    We showed how symbolic
    retracing can be implemented on top of symbolic execution
    engines, model checkers and deductive verifiers.
  \item \emph{Partial verification}, the embedded use of symbolic
    retracing in verification tools.  While
    abstraction \cite{ClarkeGJLV00} and bounded verification
    \cite{ClarkeBRZ01} are well-known approximative verification
    strategies, partial verification is so far little explored.
    Partial verification is methodologically close to
    \emph{symbolic testing}.
  \end{enumerate}
\end{enumerate}

\subsubsection{Future Work.}
The next step is to further pursue the different lines of investigation
listed above under item~\ref{item:cfimpl} with more stable
implementations and a systematic evaluation of different retracing
approaches.

The value of a debugging tool like ProRunVis depends on the environment
where it is used: currently, there is only a GUI for the source code
and the control flow navigation. An option to see variable values
by instantiation of the symbolic trace (as we do with symbolic
testing) remains future work.

Another way to go is to combine symbolic testing with test-case generators,
for example fuzzing.
A toolchain for Java based on a fuzzer and a
partial verifier implemented on top of KeY~\cite{lncs10001} is under
construction. This also includes a more stable implementation of
partial verification in KeY.
We intend to combine debugging and partial verification
with an interactive tool that guides a developer to create
specifications incrementally~\cite{FASEpaper}.